\documentclass[twocolumn]{aastex7}

\usepackage{amsmath}
\usepackage{enumitem}

\graphicspath{{./}{figures/}}

\begin{document}

\title{Sample Size Requirements for Detecting Age Evolution of the Planet Radius Distribution}
\shorttitle{SBI Occurrence}
\shortauthors{Dattilo \& Ford}

\author[0000-0002-1092-2995]{Anne Dattilo}
\affiliation{Department of Astronomy and Astrophysics, 525 Davey Laboratory, 251 Pollock Road, Penn State University, University Park, PA 16802, USA}
\affiliation{Center for Exoplanets and Habitable Worlds, 525 Davey Laboratory, 251 Pollock Road, Penn State University, University Park, PA 16802, USA}
\affiliation{Institute for Computational and Data Sciences, Penn State University, University Park, PA 16802, USA}
\email{adattilo@psu.edu}

\author[0000-0001-6545-639X]{Eric B. Ford}
\affiliation{Department of Astronomy and Astrophysics, 525 Davey Laboratory, 251 Pollock Road, Penn State University, University Park, PA 16802, USA}
\affiliation{Center for Exoplanets and Habitable Worlds, 525 Davey Laboratory, 251 Pollock Road, Penn State University, University Park, PA 16802, USA}
\affiliation{Institute for Computational and Data Sciences, Penn State University, University Park, PA 16802, USA}
\affiliation{Center for Astrostatistics \& Astroinformatics, 525 Davey Laboratory, 251 Pollock Road, Penn State University, University Park, PA 16802, USA}
\email{eford@psu.edu}

\received{October 19, 2026}

\begin{abstract}
The radius distribution of small, close-in exoplanets is predicted to evolve with stellar age. Measuring this evolution requires comparing occurrence rates across age-selected stellar subsamples. Small sample sizes and imprecise stellar ages have historically prevented robust inference. We present a simulation-based inference framework for the planet radius distribution, coupling a forward model of transit survey observations, including per-star detection completeness and radius measurement noise, to an amortized neural posterior estimator. Once trained on simulated observations, the network returns full posteriors in milliseconds, making it feasible to marginalize over stellar age uncertainties by Monte Carlo. On simulated samples of 85,000 stars, the framework recovers all population parameters, passes simulation-based calibration at every credible level tested, and agrees with explicit-likelihood MCMC. We find that posterior precision is set by the number of detected planets for stellar sample sizes of 2,000--85,000 stars. We model a planet radius distribution as two lognormal distributions and find that the fraction of super-Earths and occurrence rate are well constrained with $\sim$40 detected planets; the peak locations requires $\sim$200; and the population widths require a sample comparable to the entire Kepler FGK catalog. Resolving changes in the radius distribution predicted by atmospheric evolution models requires of order $10^3$ detected planets around age-dated young stars, some forty times the current young Kepler sample but within reach of the combined surveys of TESS, PLATO, and Roman.
\end{abstract}


\section{Introduction}\label{sec:intro}
The radius distribution of small planets traces the outcomes of planet formation and evolution. Atmospheric mass loss processes such as photoevaporation and core-powered mass loss sculpt a bimodal radius distribution, producing a gap between super-Earths ($\sim$1.0--1.8\,R$_\oplus$) and sub-Neptunes ($\sim$1.8--3.5\,R$_\oplus$) \citep{owen2017, fulton2017, vaneylan2018, gupta2020, khu2020}. Because these mass loss mechanisms occur mostly within the first few hundred Myr, young planets should still have their primordial envelopes, shifting the sub-Neptune population toward larger radii relative to the mature population. The relative sizes of the super-Earth and sub-Neptune populations, as well as the location of the sub-Neptune peak should therefore evolve with time \citep{gupta2020, rogers2021}. 

However, testing this prediction is difficult for two reasons. First, young transiting planets are rare. Planet occurrence rates are roughly constant with stellar age \citep{fernandes2025}, but young stars make up a small fraction of any magnitude-limited survey. Therefore, detected young planets number in the dozens rather than thousands. Second, stellar ages are notoriously imprecise. Isochrone-derived ages for main-sequence FGK dwarfs have uncertainties of 30--50\% \citep{berger2020a}, and gyrochronological ages are unavailable for most field stars. Any age-binned analysis must deal with both small sample sizes and substantial contamination between age groups.

We are entering an era where these obstacles can be overcome. The Kepler mission alone provides more than 180,000 target stars with homogeneous completeness characterization and more than 4,000 planet candidates, and recent works provide age estimates for nearly the full sample \citep{berger2020a}. Looking ahead, there are many space-based missions (TESS, PLATO, Gaia, Roman) that will produce large planet catalogs in the coming years.
The combined yield of these surveys will push planet samples into the tens of thousands, with age constraints of varying quality for many of the host stars.

In order to exploit these growing samples, we need inference methods that can (1) accommodate the complex, survey-specific selection functions that shape stellar, and therefore planet, populations, (2) propagate large, asymmetric uncertainties, and (3) scale efficiently to the repeated re-analysis as required to marginalize over uncertainties in stellar properties. Traditional occurrence rate methods based on inverse detection efficiency \citep[e.g.,][]{howard2012, petigura2018} satisfy (1) but struggle with (2) and (3); approximate Bayesian computation \citep[e.g.,][]{hsu2019, kunimoto2020b} satisfies (1) and (2) but struggles with (3). 
Simulation-based inference (SBI) offers a natural solution.

In SBI, a forward simulator encodes the full generative process, from intrinsic population parameters to planet detection and measurement, and a neural network learns the mapping from simulated observations to posterior distributions over the population parameters \citep{papamakarios2019, radev2023}. Once trained, this network can produce posterior samples for any observed dataset in milliseconds. This makes it feasible to repeat the inference across thousands of Monte Carlo age realizations in order to marginalize over age uncertainty at negligible additional cost. Further, because SBI is amortized, the same trained network can be applied to different stellar subsamples (e.g., old vs.\ young, high vs.\ low mass) without retraining, enabling easy systematic exploration of how occurrence rates vary across stellar properties.

In this work, we develop an SBI framework for characterizing the planet radius distribution
(Section~\ref{sec:methods}). Before such a framework can be trusted on real data, its requirements and reliability must be established (Section~\ref{sec:model val}). We quantify how those metrics vary with stellar sample size (Section~\ref{sec:sweep}). We then quantify the shift in radius distribution parameters that is detectable as a function of sample size and age-group contamination (Sections~\ref{sec:min shift} \& \ref{sec:age contam}). We discuss the benefits of this methodology and look towards future surveys (Section~\ref{sec:disc}), and finally conclude in Section~\ref{sec:conclusion}.

\section{Methods}\label{sec:methods}

\subsection{Overview: Simulation-Based Inference}\label{sec:sbi}
We measure planet occurrence rates using SBI, a class of statistical methods that estimate posterior distributions by learning from simulated data rather than from an explicit likelihood function. In traditional occurrence rate analyses, the likelihood (the probability of observing the data given a set of population parameters) must be evaluated directly. For realistic forward models that include large stellar samples, per-star detection completeness, and measurement uncertainties, this likelihood is computationally intractable. SBI circumvents the requirement of an analytic likelihood entirely. Instead, we define a simulator that produces realistic synthetic observations and then train a set of neural networks to learn the mapping from observations to parameter posteriors.

Specifically, we employ Neural Posterior Estimation (NPE), where an amortized density estimator is trained once on a set of simulated datasets. Once training is complete, inferring the posterior for any new observed dataset requires only a single forward pass through the network, at a computational cost of milliseconds. This amortization is particularly valuable for stellar catalogs with large, non-Gaussian uncertainties. We can create thousands of potential catalogs with stellar parameters drawn from their uncertainty distributions and repeat the inference ad nauseam.

\begin{figure}
    \centering
    \includegraphics[width=\columnwidth]{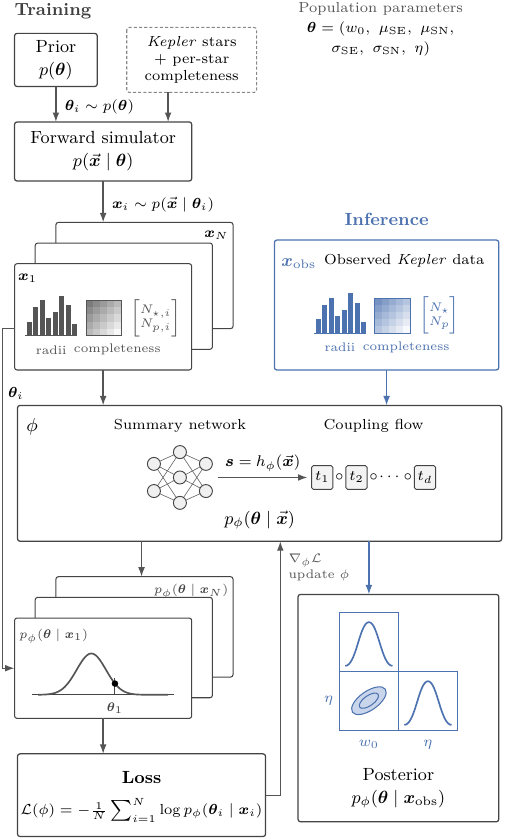}
    \caption{Schematic of the simulation-based inference workflow. \textit{Training} (black, left). Population parameters $\boldsymbol{\theta}_i$ are drawn from the prior $p(\boldsymbol{\theta})$ and passed, along with the Kepler stellar sample and its per-star completeness, to the forward simulator $p(\vec{\boldsymbol{x}}\mid\boldsymbol{\theta})$. Each simulation $\boldsymbol{x}_i$ is a histogram of detected planet radii, a completeness summary, and simulated star and planet counts $N_\star, N_p$. The network $\phi$ embeds each $\boldsymbol{x}_i$ into a summary vector $\boldsymbol{s}_i = h_\phi(\boldsymbol{x}_i)$ with a summary network, which then conditions a normalizing flow with $d$ invertible coupling transforms $t_1 \circ \cdots \circ t_d$. Together, they define the conditional density $p_\phi (\boldsymbol\theta \mid \vec{\boldsymbol{x}})$. The conditional density is evaluated at the true parameters, $p_\phi(\boldsymbol\theta_i \mid \boldsymbol{x}_i)$, and the loss $\mathcal{L}(\phi)$ is computed as the mean of $-\log p_\phi(\boldsymbol\theta_i \mid \boldsymbol{x}_i)$ over $N$ training pairs. The gradient of the loss is used to update the weights of the combined summary network and coupling flow (arrow from the loss back to $\phi$).
    \textit{Inference} (blue, right). The trained network is applied to the observed Kepler data $\boldsymbol{x}_\mathrm{obs}$, giving the posterior $p_\phi(\boldsymbol{\theta} \mid \boldsymbol{x}_\mathrm{obs})$ without more simulation or training.}
    \label{fig:arch}
\end{figure}

Our implementation uses \texttt{bayesflow} \citep{radev2023, kuhmichel2026}, an open-source probabilistic deep learning framework built on JAX/Keras. We create a population model (Section~\ref{sec:population model}) to generate datasets using thousands of different radius distributions, then summarize the simulated surveys (radius distributions, completeness maps, star and planet counts) with a neural network (Section~\ref{sec:summary network}). A normalizing flow is placed on top of this neural network to map arbitrarily complex parameter posterior distributions to a Gaussian distribution for efficient posterior analysis (Section~\ref{sec:inference network}). Figure~\ref{fig:arch} summarizes this workflow.

\subsection{Stellar Sample}\label{sec:stars}
The parent population we consider is the union of the well-behaved FGK population from \citet[][82{,}912 stars]{berger2020a} and additional FGK age-dated stars from \citet[][7{,}424 stars]{bouma2023}. Details of the quality cuts used to define the ``well-behaved FGK population'' are described in \citet{dattilo2023}. In total, we use $90{,}336$ stars in the combined sample.

\subsection{Population Model}\label{sec:population model}

We model the intrinsic planet radius distribution as a bimodal mixture of two log-normal components, representing the super-Earth and sub-Neptune populations separated by the radius gap \citep{owen2017, fulton2017, vaneylan2018}. 
The occurrence rate per star as a function of radius is then:

\begin{equation}
\begin{split}
    \frac{d\Gamma (R_p)}{d\log_{10} R_p} = \eta \Big[ &w_0\, \mathcal{N}\!\left(\log_{10} R_p \mid \log_{10} \mu_\mathrm{SE},\, \sigma_\mathrm{SE}'\right) \\
    + &(1-w_0)\, \mathcal{N}\!\left(\log_{10} R_p \mid \log_{10} \mu_\mathrm{SN},\, \sigma_\mathrm{SN}'\right) \Big],
\end{split}
\end{equation}
\noindent
where $\mu_\mathrm{SE}$ and $\mu_\mathrm{SN}$ are the peak radii of the super-Earth and sub-Neptune populations, respectively; $\sigma_\mathrm{SE}'$ and $\sigma_\mathrm{SN}'$ are the corresponding widths in log-space (related to the natural-space widths by $\sigma' = \sqrt{\ln\left(1 + (\sigma/\mu)^2\right)}/\ln 10$); $w_0$ is the fraction of super-Earths; and $\eta$ is the mean rate of planets per star integrated over the full period range, 1--500 days.

This leaves us with six parameters to infer: $\boldsymbol{\theta} = (w_0, \mu_\mathrm{SE}, \mu_\mathrm{SN}, \sigma_\mathrm{SE}, \sigma_\mathrm{SN}, \eta)$. To simulate a planet sample, we draw each parameter from uniform distributions on the priors $w_0 \in [0.05, 0.95]$, $\mu_\mathrm{SE} \in [0.8, 1.8]\,$R$_\oplus$, $\mu_\mathrm{SN} \in [1.8, 3.5]\,$R$_\oplus$, $\sigma_\mathrm{SE}, \sigma_\mathrm{SN} \in [0.05, 0.75]\,$R$_\oplus$, and $\eta \in [1.0, 2.5]\,$ and pass each draw through the forward simulator.

Not every stellar sample contains enough information to constrain all six parameters simultaneously. As we will show in Section~\ref{sec:sweep}, the number of parameters a sample can usefully constrain grows with the number of detected planets it contains. We train a ladder of five nested model variants with two to six free parameters (Table~\ref{tab:ladder}). In each variant, the parameters that are not free are fixed at fiducial values based on the mature Kepler population ($w_0 = 0.53$, $\mu_\mathrm{SE} = 1.32$\,R$_\oplus$, $\mu_\mathrm{SN} = 2.55\,$R$_\oplus$, $\sigma_\mathrm{SE} = 0.29\,$R$_\oplus$, $\sigma_\mathrm{SN} = 0.48\,$R$_\oplus$). 

Each rung of the ladder answers a progressively more detailed science question. The 2-parameter variant measures the fraction of super-Earths and the overall occurrence rate. This fraction is the simplest observable of atmospheric mass-loss evolution, which converts sub-Neptunes into super-Earths. The 3-parameter variant frees the sub-Neptune peak location, and the 4-parameter variant adds the super-Earth peak: these two peak locations are the observables most directly tied to the predicted age evolution of the radius gap. The 5-parameter variant additionally frees the sub-Neptune width, which is the better-measured of the two widths because the sub-Neptune population sits where detection completeness is highest. The full 6-parameter variant frees the super-Earth width as well, providing a complete description of the bimodal distribution. In the main text we validate the 4-parameter variant; the remaining variants (Table~\ref{tab:ladder}) are validated in Appendix~\ref{app:val}.

\begin{deluxetable}{lccccccc}
\tablecaption{The ladder of nested model variants. \label{tab:ladder}}
\tablehead{
\colhead{Variant} & \colhead{Free parameters} & \colhead{Radius bins} & \colhead{Summary dim.} & \colhead{Flow depth} & \colhead{$N_{\mathrm{train}}$} & 
\colhead{$N_{\mathrm{val}}$} & \colhead{Trainable params.}
}
\startdata
2-param & $w_0,\ \eta$            & 2  & 16 & 6  & 262,144   & 65,536  & 250,124 \\
3-param & $+\ \mu_\mathrm{SN}$    & 15 & 32 & 8  & 524,288   & 131,072 & 369,164 \\
4-param & $+\ \mu_\mathrm{SE}$    & 15 & 32 & 12 & 2,097,152 & 524,288 & 372,268\\
5-param & $+\ \sigma_\mathrm{SN}$ & 15 & 48 & 16 & 2,097,152 & 524,288 & 599,212\\
6-param & $+\ \sigma_\mathrm{SE}$ & 15 & 64 & 16 & 2,097,152 & 524,288 & 862,028\\
\enddata
\tablecomments{Free parameters increase from top to bottom row: each row refers to a model variant where all parameters of the row above it plus the one listed are free parameters, and fixes the remaining parameters at the fiducial values given in the text. The 2-parameter variant observes only the planet counts above and below the radius gap (two bins with edges at $1.0$, $1.8$, and 4.0\,R$_\oplus$); all other variants use the 15-bin histogram. The summary dimension is the width of the embedding the summary network produces (Section~\ref{sec:summary network}), and the flow depth is the number of affine coupling layers in the inference network (Section~\ref{sec:inference network}). $N_{train}$ is the number of simulations used for training and $N_{val}$ is the number of simulations used for validation. Trainable parameters is the combined number of trainable parameters for the summary and inference networks.}
\end{deluxetable}

\subsubsection{Forward Simulator}\label{sec:forward simulator}
For each simulated dataset, we first draw a random subsample of $N_\star$ stars from the full stellar catalog (Table~\ref{tab:ladder}). This reflects the range of stellar subgroup sizes we expect to analyze when dividing the catalog by age, effective temperature, or other stellar properties.

\noindent\textbf{Planet generation.} Each star in the subsample is assigned a number of intrinsic planets drawn from a Poisson distribution with mean rate $\eta$. Each planet is assigned to either the super-Earth ($w_0$) or sub-Neptune ($1 - w_0$) population by a Bernoulli draw, and its radius is then drawn from the corresponding log-normal component. Each planet draws an orbital period from their respective period distribution from \citet{dattilo2023}, $df/d\log P \propto P^{\beta}\left(1 - e^{-(P/P_0)^{\gamma}}\right)$, with separate parameters for the super-Earth ($\beta=0.26$, $\gamma=2.5$, $P_0=4.10$~d) and sub-Neptune ($\beta=0.17$, $\gamma=1.94$, $P_0=11.12$~d) populations.

\noindent\textbf{Detection.} Each synthetic planet is subjected to the per-star detection completeness evaluated at its period and radius. The completeness for each star is precomputed from injection-recovery tests and stored as a two-dimensional grid in period-radius space, via a modified version of \texttt{KeplerPORTs} \citep[][ see also \citealt{dattilo2023}]{burke2017}. A planet is retained as ``detected'' with probability equal to its completeness value. To simulate the effect of measurement noise on the recovered radius, we add scatter to the detected radii via an individual fractional uncertainty that ranges from 2\% for planets in high-completeness regions to 30\% for planets near the detection limit.

\noindent\textbf{Observation.} The final output of each simulation is a dictionary with: (1) the total number of stars, $N_\star$, (2) the total number of detected planets, $N_p$, (3) a histogram of detected planet radii in 15 logarithmically spaced bins spanning 1.0--4.0\,R$_\oplus$, and (4) the mean and standard deviation of the 2D completeness map across the simulated stellar subsample.

\noindent\subsubsection{Training Data Generation}\label{sec:training data}
Training data are generated by drawing parameter vectors $\boldsymbol{\theta}$ from the prior and running the forward simulator. To ensure thorough and uniform coverage of the six-dimensional parameter space, we use a scrambled Sobol sequence \citep{sobol1967} rather than independent random draws. Training and validation set sizes are listed in Table~\ref{tab:ladder}.

\noindent\subsection{Summary Network}\label{sec:summary network}
The summary network compresses the high-dimensional dictionary output of the forward simulator to smaller latent embedding parameters using a dedicated neural network. Embeddings are a vector of learned features that summarize the simulated surveys.
The summary network takes four distinct input streams derived from the radius histogram, the averaged completeness map and its standard deviation, and the stellar and planet sample size, before combining them into a bounded summary embedding.
The input streams are:

\begin{enumerate}
	\item  \textbf{Scalar channels.} The log-transformed stellar count $\log(N_\star + 1)$ and detected planet count $\log(N_p + 1)$ are appended directly to the combined representation. Together they encode the overall precision of the observation: a large $N_\star$ implies a lower-variance histogram at fixed occurrence rate.
	\item \textbf{Completeness-corrected total rate.} We separately give an estimate of the total occurrence rate, $\log(1 + \sum_k (n_k / \bar{C}_k) / N_\star)$. This scalar encodes approximately the quantity $\eta$ that the model is trying to infer, and is processed by two fully connected layers (16 and 8 units).
    \item \textbf{Planet encoder.} The radius histogram $\{n_k\}$ is transformed into three parallel channels: (1) the Anscombe-transformed raw counts $2\sqrt{n_k + 3/8}$, which stabilize the Poisson variance of each bin to approximately unity; (2) the log per-star rate $\log(1 + n_k / N_\star)$; and (3) a completeness-corrected rate $\log(1 + (n_k / N_\star) / \bar{C}_k)$, where $\bar{C}_k$ is the mean completeness of the stellar subsample in bin $k$. This third channel is the inverse detection efficiency estimate of the intrinsic occurrence rate per bin. The resulting $(15 \times 3)$ array is passed through two fully connected layers (128 and 64 units, ReLU activation).
	\item \textbf{Completeness encoder.} The mean and standard deviation of the completeness map, marginalized over periods and radii within each radius bin, are concatenated and passed through two fully connected layers. This stream informs the network of the effective sensitivity of the specific stellar subsample (32 and 16 units).
\end{enumerate}

All streams are concatenated, passed through a layer normalization, and processed by a final three-layer MLP (64 and 64 units with ReLU activation, followed by an output layer with hyperbolic tangent activation) to produce a bounded summary embedding.

\subsection{Inference Network}\label{sec:inference network}
The summary embedding is passed to a normalizing flow, which learns to map the summary to the posterior over $\boldsymbol{\theta}$. A normalizing flow is a neural network that represents a flexible probability distribution by learning an invertible transformation between a simple base distribution (here a multivariate Gaussian) and the target posterior. At inference time, posterior samples are obtained by drawing from the base distribution and applying the learned inverse transformation. The log-probability of any particular $\boldsymbol{\theta}$ can be evaluated exactly via the change-of-variables formula.

For the 4-parameter model, we use a coupling flow \citep{dinh2016} which stacks $N_{depth}$=12 invertible affine coupling layers with random permutations and activation normalization between each layer. The reduced-parameter models have shallower depths, described in Table~\ref{tab:ladder}. Prior to inference, the target parameters are standardized to zero mean and unit variance. The total number of trainable parameters in each model is listed in Table~\ref{tab:ladder}.

\subsection{Training}\label{sec:training}
The full network (summary network and normalizing flow jointly) is trained to maximize the log-probability of the true parameter $\boldsymbol{\theta}$ under the learned posterior conditioned on each simulation. This is equivalent to minimizing the expected Kullback-Leibler divergence between the learned and true posteriors \citep{papamakarios2019}. Training uses the Adam optimizer with a cosine-annealing learning rate schedule.

We train on the pre-generated simulation library, with a batch size that scales with the size of that library: 1{,}024 for the 2-parameter model, 2{,}048 for the 3-parameter model, and 4{,}096 for the 4-, 5-, and 6-parameter models. Validation loss is evaluated every five epochs on the held-out validation set. We train each network for 2{,}000 epochs. 

\section{Model Validation}\label{sec:model val}
We assess each trained model on a common test set. The test set consists of 500 independent simulations: we draw a parameter vector $\boldsymbol{\theta}_i$ from the prior, run the forward simulator to obtain a synthetic observation $x_i$, and pass it through the trained network to draw 500 samples from the approximate posterior $q_\phi(\boldsymbol\theta | x_i)$. Unless noted otherwise, evaluations use $N_\star = 85{,}000$, approximating the size of the full Kepler FGK sample from \citet{berger2020a}.

We validate the model ladder using three complementary diagnostics: parameter recovery on simulated data, simulation-based calibration (SBC) of posterior coverage, and comparison against traditional MCMC inference. The results of each validation diagnostic for the 4-parameter model are discussed here; diagnostics for all other models can be seen in Appendix~\ref{app:val}.

All models were validated across a range of stellar sample sizes from 2{,}--85{,}000. The simpler 2- and 3-parameter models meet all recovery, coverage, and MCMC-agreement criteria down to 2{,}000 stars, the 4- and 5-parameters models down to roughly 10{,}000--15{,}000 stars, and the 6 parameter model only above 50{,}000 stars. Model dependence on stellar sample size is discussed further in Section~\ref{sec:sweep}.

\subsection{Parameter recovery}\label{sec:recovery}
Because the truth $\boldsymbol{\theta}_i$ is known for each test simulation, we can compare the posterior medians to the truth to test how accurate and precise the recovery of each parameter is. To quantify this, we compute the Pearson correlation $R$ between the posterior median and the truth, and a normalized root mean square error (NRMSE), the RMS residual divided by the standard deviation of the true values. 

\begin{figure}
    \centering
    \includegraphics[width=\columnwidth]{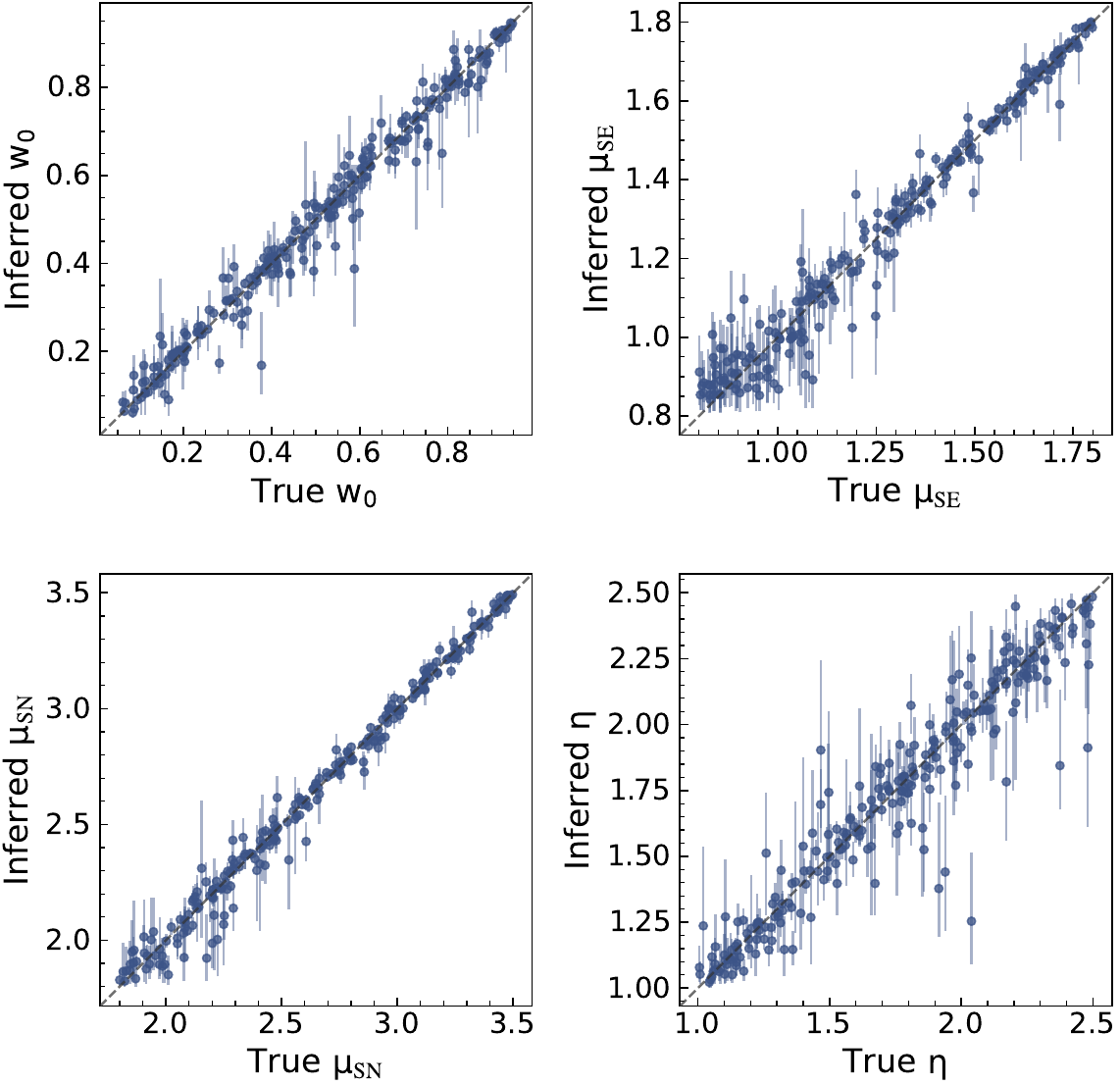}
    \caption{Parameter recovery for the 4-parameter model on 500 simulated datasets with $N_\star = 85{,}000$. Each point compares the posterior median to the true parameter value with 1$\sigma$ error bars.}
    \label{fig:recovery4}
\end{figure}

Figure~\ref{fig:recovery4} shows recovery for the 4-parameter model. All four parameters are recovered with R $\geq$ 0.96, and the peak locations, the key observables for radius-gap evolution, are the best-recovered parameters (R = 0.99 for both $\mu_\mathrm{SE}$ and $\mu_\mathrm{SN}$, with NRMSE of 0.17 and 0.12). The occurrence rate $\eta$ is the least well recovered (R = 0.96, NRMSE = 0.29). For full recovery statistics for all models see Table~\ref{tab:recovery} in Appendix~\ref{app:val}.

\subsection{Simulation-based calibration}\label{sec:sbc}
Parameter recovery tests posterior accuracy, but it does not test whether the posterior uncertainties are well-calibrated, i.e., whether the reported credible intervals have the correct coverage. We assess the calibration using simulation-based calibration \citep[SBC;][]{talts2018}.

SBC asks ``are the reported uncertainties trustworthy?'' Across many simulated datasets, the true parameter value should fall within the X\% credible interval approximately X\% of the time, e.g., in 90 out of 100 tests the true parameter value should fall within the 90\% credible interval. Systematic differences would indicate that the posteriors are too narrow (overconfident) or too wide (underconfident).

We implement this test using posterior ranks for each marginalized posterior. For each of the 500 test simulations, we count the fraction of posterior samples that fall below the true parameter value. If the posterior is well-calibrated, this fraction should be uniformly distributed between 0 and 1, because the true parameter value is equally likely to fall anywhere within a correctly specified posterior. The empirical cumulative distribution function (ECDF) of the normalized ranks should therefore follow a diagonal line; deviations from the diagonal point to miscalibration.

\begin{figure}
    \centering
    \includegraphics[width=\columnwidth]{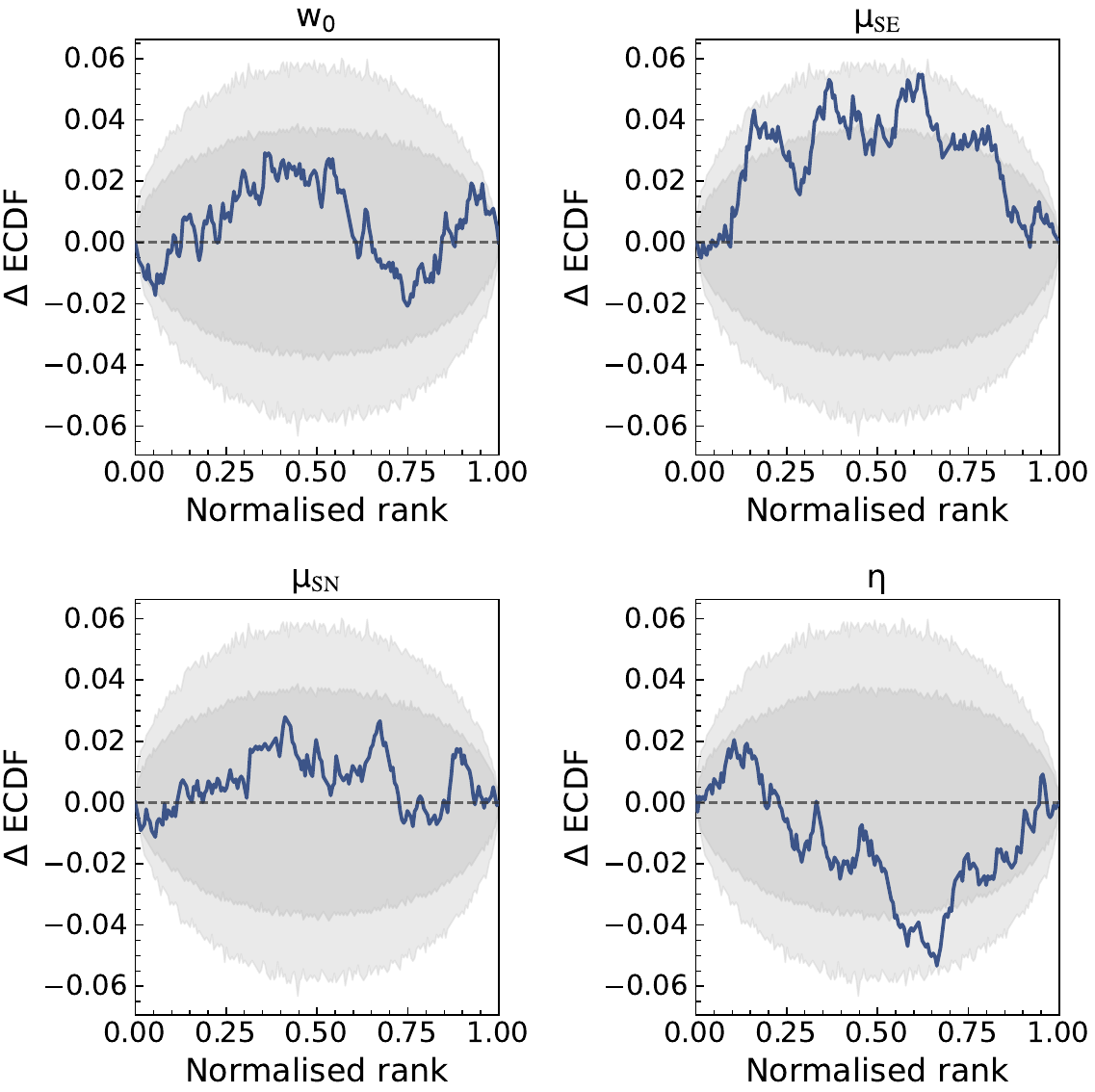}
    \caption{Simulation-based calibration for the 4-parameter model: the difference between the empirical CDF of the normalized posterior ranks and the uniform CDF for each parameter. The gray bands are the 99.5\% (outer) and 95\% (inner) confidence envelopes expected from sampling noise for 500 test simulations. All parameters remain within the 99.5\% envelope, indicating well-calibrated posteriors.}
    \label{fig:ecdf}
\end{figure}

We plot the difference between the observed ECDF and the expected diagonal, so that a well-calibrated model produces a flat line at zero, in Figure~\ref{fig:ecdf}. This representation makes small deviations easier to identify than in a standard ECDF plot. The gray bands show the 99.5\% (outer) and 95\% (inner) confidence envelopes expected from random sampling noise alone. All four parameters remain within or at the boundary of the 99.5\% envelope, indicating well-calibrated posteriors.
Empirical coverage at the 50\%, 68\%, 90\%, and 95\% nominal credible levels is within 0.03 of nominal for all four parameters (Table~\ref{tab:sbc} in Appendix~\ref{app:val}).

\subsection{Comparison with MCMC}\label{sec:mcmc}
As an independent validation, we compare our amortized SBI posteriors against Markov chain Monte Carlo (MCMC) inference using \texttt{emcee} \citep{emcee} on synthetic data with known ground truth. The MCMC likelihood evaluates the Poisson probability of the observed radius histogram given the forward model predictions, marginalizing over completeness analytically.

We generate ten synthetic datasets with set parameter values ($w_0 = 0.53$, $\mu_\mathrm{SE} = 1.32$\,R$_{\oplus}$, $\mu_\mathrm{SN} = 2.55$\,R$_{\oplus}$, $\sigma_\mathrm{SE} = 0.29$\,R$_{\oplus}$, $\sigma_\mathrm{SN} = 0.48$\,R$_{\oplus}$, $\eta = 1.80$), each an independent realization with $N_\star = 85{,}000$ ($\sim$1{,}900 detected planets), and run both inference methods on each dataset. For the SBI case, this entails a single pass through the trained network. For the MCMC case, we sample with 32 walkers, running 15,000 steps and discarding the first 1,000 as burn-in for the 4-parameter model. In every run the retained chain exceeds 50 times the longest integrated autocorrelation time, satisfying the standard convergence criterion.

\begin{figure}
    \centering
    \includegraphics[width=\columnwidth]{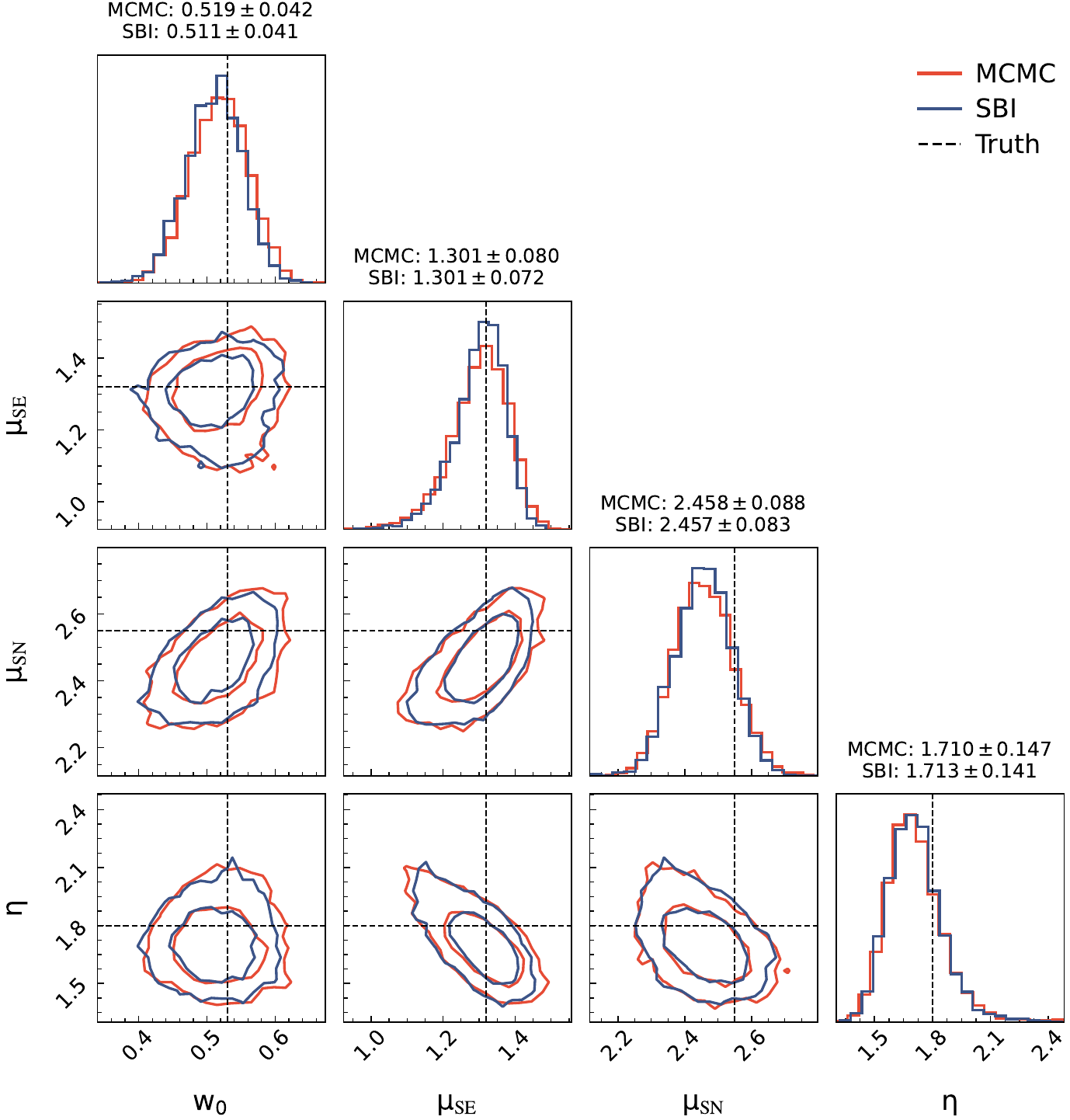}
    \caption{Corner plot comparing SBI (blue) and MCMC (red) posteriors for a representative synthetic dataset generated from the 4-parameter model at the fiducial parameter values (black dashed lines) with $N_\star = 15{,}000$ ($\sim$330 detected planets). The marginal mean and standard deviation from each method are printed above the corresponding parameter; contours mark the 68\% and 95\% credible regions. The two posteriors agree in location, width, and parameter covariances.}
    \label{fig:mcmc4}
\end{figure}

Figure~\ref{fig:mcmc4} shows a representative dataset, with the marginal mean and standard deviation of each method printed above the corresponding parameter. The two methods agree closely: across all ten datasets and all four parameters, the posterior means agree to within $0.3\,\sigma$.

\section{Results}\label{sec:results}

\subsection{Dependence on Sample Size}\label{sec:sweep}
Because neural posterior estimation is amortized, a single trained network can produce posteriors for stellar samples of any size, from 1{,}000 to nearly 100{,}000 stars. However, the quality of those posteriors (their accuracy and precision) depends on the amount of information in the data, which scales with the number of detected planets. We quantify how inference degrades as the stellar sample shrinks, climbing the model ladder of Section~\ref{sec:population model} rung by rung. We use this to determine which existing and future stellar catalogs would yield scientifically useful constraints.

We evaluate each trained model on simulated datasets at seven stellar sample sizes between $N_\star = 2{,}000$ and 85{,}000, running 500 recovery tests at each size. For each test, we draw a random $\boldsymbol\theta$ from the prior, simulate a survey via the forward simulator, perform inference, and compare the posterior to the known truth. 

\begin{figure*}
    \centering
    \includegraphics[width=\textwidth]{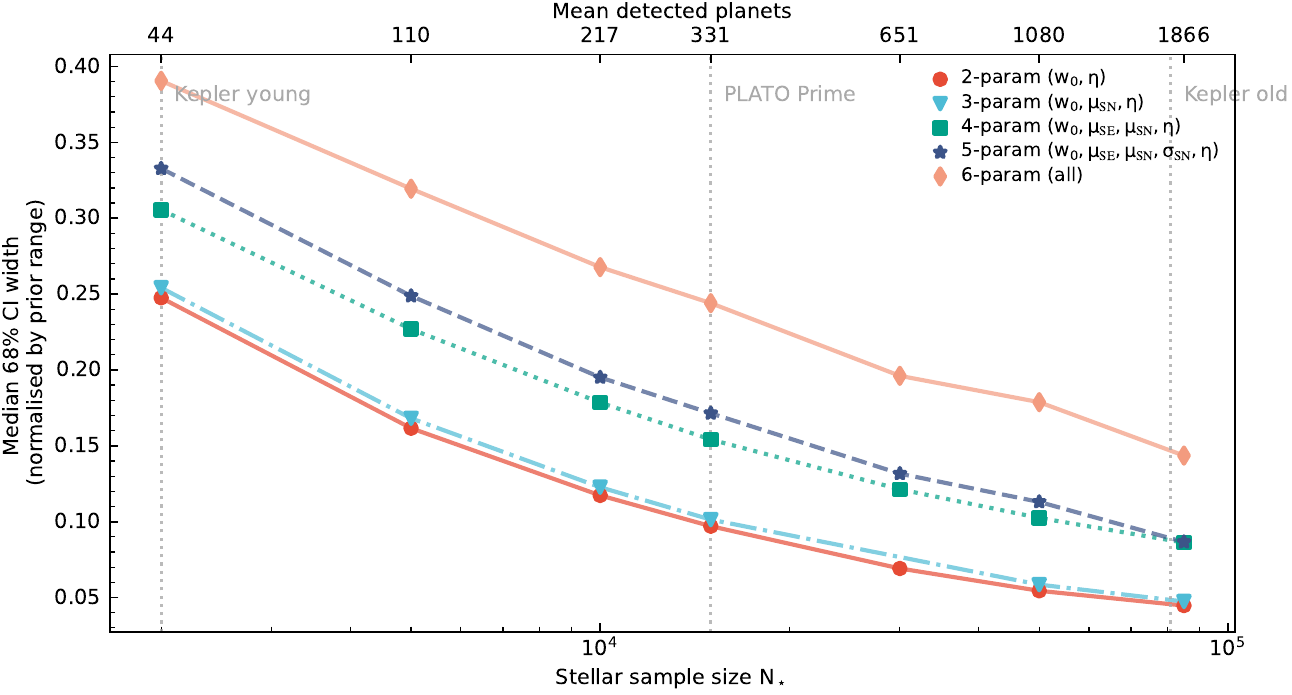}
    \caption{Posterior precision vs. stellar sample size for each model variant. The y-axis shows the average 68\% credible-interval width of the marginal posteriors of free parameters, normalized by the prior range. The top axis gives the mean number of detected planets. Vertical dashed lines mark the sizes of representative samples: an old/young split of the \citet{berger2020a} catalog ($\sim$2{,}000 young/$\sim$81{,}000 old stars) and the PLATO Prime sample (15{,}000 stars).}
    \label{fig:sweep}
\end{figure*}

Figure~\ref{fig:sweep} shows the precision of each model as a function of $N_\star$. Because each model variant has a different number of parameters, measured in different units, we compare a single normalized precision for each. Every free parameter's 68\% credible-interval width is divided by its prior range; this value is then averaged across all model variant's free parameters and plotted as a function of $N_\star$. The top axis translates $N_\star$ into the mean number of detected planets. Vertical lines mark the sizes of representative age-dated Kepler stellar samples (an old star/young star split at 1\,Gyr of the isochrone-age catalog of \citet{berger2020a}; $\sim$2{,}000 young/$\sim$81{,}000 old stars) and the PLATO Prime sample (15{,}000 stars).

Two features stand out. First, precision improves monotonically with sample size for every variant: the 2-parameter variant tightens from a normalized width of 0.25 at $N_\star = 2{,}000$ to 0.045 at $85{,}000$, and even the 6-parameter variant improves from 0.39 to 0.14. Second, the curves are ordered by model complexity at every sample size, and the penalty for complexity is substantial: at the full catalog size the 6-parameter variant is three times less precise than the 2-parameter variant on the same data.

There is a distinct jump in the precision of the model when it is asked to constrain the super-Earth population. While the 2- and 3-parameter models are very similar in their precisions, the 4-parameter model jumps to worse, and a similar jump can be seen between the 5- and 6-parameter models. This is not surprising because the detection efficiency below $\sim1.3$\,R$_\oplus$ is much lower than that of the sub-Neptune regime, so there are fewer planets to extract information from.

\subsection{Minimum detectable shift}\label{sec:min shift}
If atmospheric mass loss is the dominant evolutionary process for sub-Neptunes, it should leave two demographic features: a higher ratio of sub-Neptunes to super-Earths at younger ages than older ages, and a sub-Neptune radius peak that sits at smaller radii in older systems. Both trends have been reported in observed planet samples, but neither has been measured as a completeness-corrected occurrence rate. We therefore look at how large a difference must there be to be detectable in current planet samples.

This is a question of precision. For parameter $\theta$, we define $\Delta\theta \equiv \theta_{\mathrm{old}} - \theta_{\mathrm{young}}$, the difference between the values inferred for two different sub-samples, and define a detection as requiring:
\begin{equation}\label{eq:detect}
    \Delta\theta > 3 \sqrt{\sigma_{\theta, \mathrm{old}}^2 + \sigma_{\theta, \mathrm{young}}^2}\,.
\end{equation}

\begin{figure*}
    \centering
    \includegraphics[width=\textwidth]{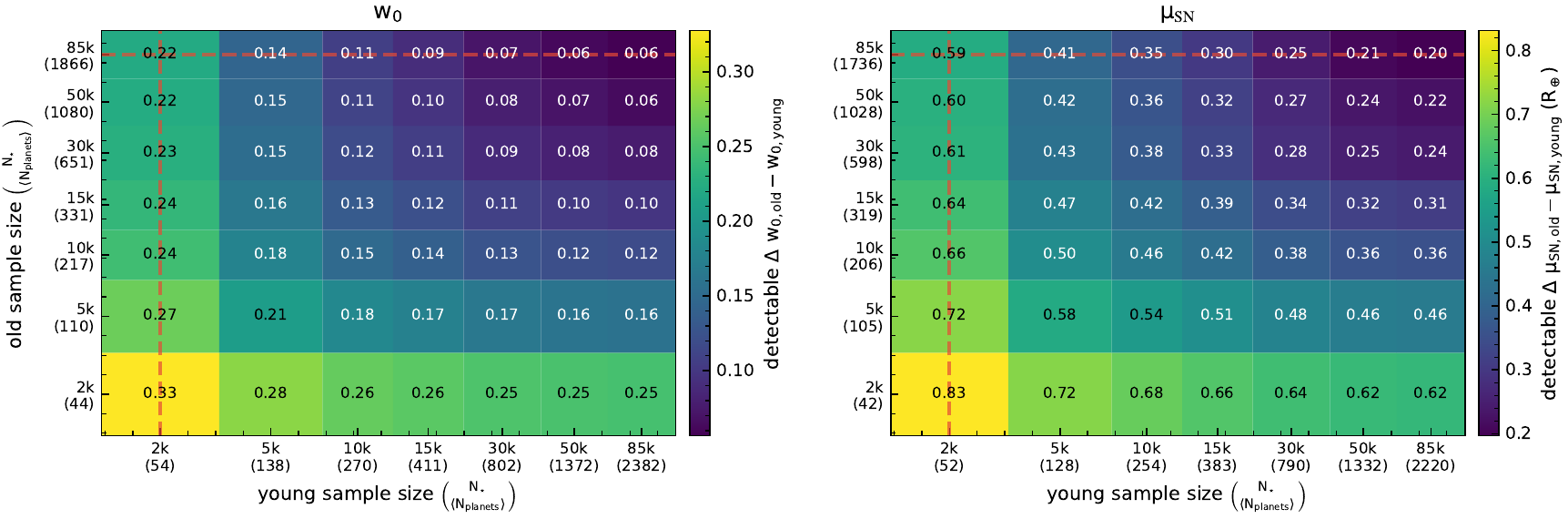}
    \caption{Minimum detectable shift for the fraction of super-Earths, $w_0$, and the sub-Neptune peak location, $\mu_\mathrm{SN}$ (at $3\sigma$; Equation~\ref{eq:detect}), as a function of the young and old subsample sizes. The axes represent both a stellar sample size (for Kepler-like detection efficiency) and a planet sample size (survey agnostic). The young ($x$) axis comes from the young-star sweep, with its own completeness distribution; the old ($y$) axis from the full-catalog sweep. Dotted lines mark the current Kepler age split ($N_\star = 2{,}000$ young against $81{,}000$ old), where the threshold is $\Delta w_0=0.22$ and $\Delta\mu_{\mathrm{SN}}=0.59\,$R$_\oplus$.}
    \label{fig:mindelta}
\end{figure*}

Using the 2- or 4-parameter models, we measure $\sigma_{\mathrm{\theta}}$ at stellar sample sizes of $N_\star = 2{,}000$, $5{,}000$, $10{,}000$, $15{,}000$, $30{,}000$, $50{,}000$, and $85{,}000$. Old samples are drawn from the full catalog. Young samples are drawn with replacement from stars younger than 1\,Gyr, so that they carry the young stars' detection completeness, which differs systematically from that of the full sample. Figure~\ref{fig:mindelta} shows the minimum detectable shift for each pair of sample sizes, for the super-Earth fraction $w_0$ and the sub-Neptune peak $\mu_{\mathrm{SN}}$.

We expect $\Delta w_0$ to be positive if mass loss converts sub-Neptunes to super-Earths over time. 
For the current Kepler sample, with $81{,}000$ old stars ($\sim$1{,}800 planets) and $2{,}000$ young stars ($\sim$50 planets), the super-Earth fraction would have to change by $\Delta w_0 = 0.22$ to be detected.
\citet{berger2020b} find that the ratio of observed super-Earths to sub-Neptunes rises from $0.61\pm0.09$ for stars younger than 1\,Gyr to $1.00\pm0.10$ for older stars, corresponding to a $\Delta w_0\approx0.13$, about 60\% of the detectable value for our current young planet sample. Approximately 7{,}000 young stars ($\sim$190 planets) are required to detect a shift of this size.

For a shift in the sub-Neptune peak, we find that it would have to shift by $\Delta = 0.59\,$R$_\oplus$. Detecting a $0.2\,$R$_\oplus$ shift, as predicted by \citet{rogers2021}, would require a young sample comparable in size to the current old Kepler sample, roughly 40 times larger than the young sample available today.

\subsection{Imprecise Stellar Ages}\label{sec:age contam}
Field stars are notoriously hard to age-date. For any arbitrary cut in age, there will be some amount of contamination---some labeled young stars will be old, and vice versa. Given the minimum detectable shift, $\Delta\theta$, from the last section, we compute the young sample size required for varying fractional age contamination. Once again, this is simply a function of precision, scaled by the contamination fraction $f$. The fraction $f$ of the labeled young stellar sample is truly old, so the observed shift dilutes to $(1-f)\,\Delta\theta$ and the labeled young planet count is artificially high.
As we compute the needed young stellar sample size for each $f$, we increase the old sample size at the Kepler ratio of 42:1\footnote{This is assuming that for any survey that observes young stars, we are also going to observe old stars. A higher proportion of young stars will decrease the total necessary size of the survey.}, effectively decreasing the uncertainty on $\Delta\theta$.

\begin{figure*}
    \centering
    \includegraphics[width=\textwidth]{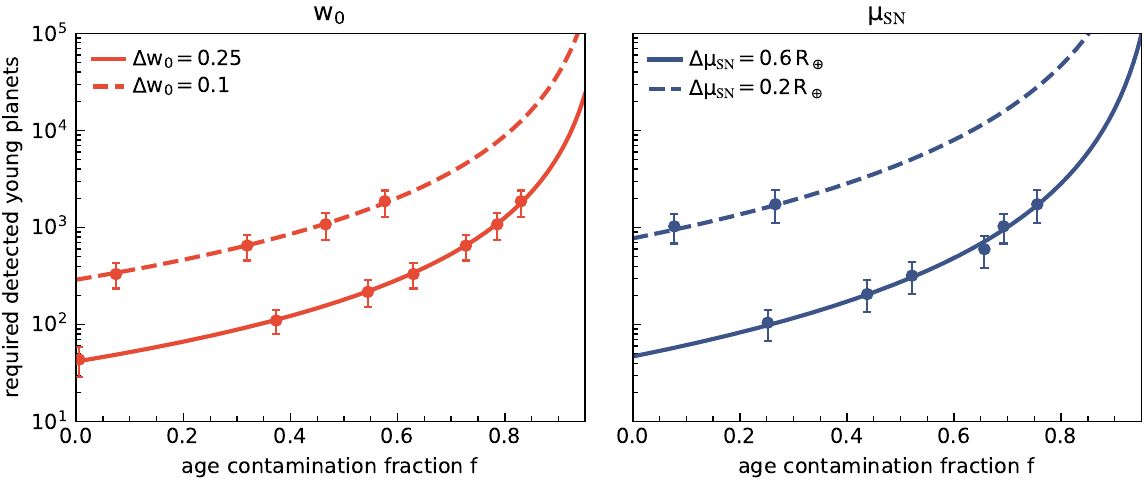}
    \caption{Young-subsample size required to detect a fixed population shift at $3\sigma$ as a function of the age-contamination fraction $f$ (the fraction of the ``young'' sample that is truly old). Left: the mixture weight $w_0$ from the 2-parameter model, with $\Delta = 0.25$ (solid) and $0.1$ (dashed). Right: the sub-Neptune peak location $\mu_\mathrm{SN}$ from the 4-parameter model, with $\Delta = 0.6$ (solid) and 0.2\,R$_\oplus$ (dashed).}
    \label{fig:fcontam}
\end{figure*}

Figure~\ref{fig:fcontam} shows the young sample needed to recover a difference in population parameters for $\Delta w_0$ and $\Delta \mu_{\textrm{SN}}$. For $\Delta w_0$ = 0.25 (solid line; left panel), we require $\sim$50 detected planets ($\sim$2{,}000 young stars); for $f = 0.5$, we require 180 young planets and 8{,}270 young stars. $\Delta w_0$ = 0.1 (dashed line) is much more difficult, requiring 290 young planets and 13{,}000 young stars ($\sim$500{,}000 total stars) for perfectly age-labeled samples.

For $\Delta \mu_{\textrm{SN}}$ = 0.6\,R$_\oplus$ (solid line; right panel), perfectly labeled ages require $\sim$50 detected planets ($\sim$2{,}300 young stars). At $f = 0.5$ this grows to $\sim$270 planets ($\sim$13{,}000 young stars), or a total survey of $\sim$570{,}000 stars with Kepler-like completeness. Contamination is expensive sample-size-wise, but not prohibitive for a shift this large. In order to resolve a smaller shift of $\Delta \mu_{\textrm{SN}}$ = 0.2\,R$_\oplus$ (dashed line), we require many more young planets: with a constant ratio of 42:1 old-to-young samples, perfect ages still require $\sim$37{,}000 young stars ($\sim$770 planets), or $\sim$66{,}000 young stars ($\sim$1{,}400 planets) at $f = 0.2$.  

\section{Discussion}\label{sec:disc}
\subsection{Computational Cost \& Amortization}\label{sec:cost}
One key advantage of the SBI approach is computational. Drawing 5{,}000 posterior samples from the trained network takes $\sim$0.1\,s, compared to $\sim$2.7 minutes for a converged MCMC chain on the same dataset. This is a per-dataset speedup of more than two orders of magnitude, and it enables analyses that require thousands of independent posterior evaluations, such as Monte Carlo propagation of stellar age uncertainties through repeated catalog splits. It also enables more complicated models with similar inference time. While training data generation and training time increase between the 2- and 6-parameter model, their inference times are equivalent.

\subsection{Future Surveys}\label{sec:surveys}
Two features of these results generalize beyond Kepler. First, the information budget is set almost entirely by the number of detected planets with well-characterized completeness, not by the number of stars surveyed. It improves monotonically with no sign of saturation up to the $\sim$1{,}800 detected planets of our largest simulated samples, though the improvement depends on how many free parameters there are (Figure~\ref{fig:sweep}). Detecting subtle evolution in the radius distribution reduces to counting planets. At $3\sigma$, resolving a $\sim0.2\,$R$_\oplus$ shift in the sub-Neptune peak requires nearly 2{,}000 detected planets around age-dated young stars. No current catalog approaches this target, but it is plausible for the combined yield of TESS, PLATO, and Roman.

TESS observes far more young stars than Kepler, many with ages from cluster or association membership, which would lower the contamination fraction $f$ (Section~\ref{sec:age contam}). Our framework carries over to other surveys, but the trained networks do not: a TESS analysis would require per-star completeness maps, including vetting efficiency, from injection--recovery \citep[which could be enabled by pipelines such as][]{fernandes2022, hotnisky2026, kunimoto2025} and a retrained network. Vetting and validation of planet candidates are a larger concern for TESS, as follow-up efforts are often heterogeneous. TESS's large pixels make blended false positives common, and dilution and low S/N around active young stars also blur radii on the scale of the $\sim$0.2\,R$_\oplus$ shift we seek. The limiting factor remains the number of reliably vetted young-star planets: the $\sim$770 needed for a $0.2\,$R$_\oplus$ shift far exceeds the handful found among $\sim$7{,}000 young TESS stars \citep{vach2024}.

The $\sim$15{,}000-star PLATO Prime sample \citep{nascimbeni2026} would yield only $\sim$300 planets with Kepler-like completeness, too few for an age split on its own. The PLATO bright sample (V $< 11$, P1+P5 samples, $\sim$245{,}000 stars) is expected to yield $\sim$1{,}200 planets \citep{rauer2025}, but at the Kepler young-to-old ratio only $\sim$30 would orbit young stars, far short of the $\sim$2{,}000 required for a 0.2\,R$_\oplus$ shift. PLATO's advantage is instead in ages: its bright hosts are practical to characterize spectroscopically, the LOPS1 field includes young clusters with independent ages, and asteroseismic ages for the brightest dwarfs directly reduce $f$.

While the primary benefit of the Roman Galactic Bulge Time Domain Survey is its potential yield $\sim$$10^5$ transiting candidates \citep{montet2017, wilson2023}, it will also benefit from the second feature this framework is able to generalize beyond Kepler: its amortized structure allows the analysis of large, uncertain stellar populations.
Most planets that will be detected by Roman will be around hosts too faint for follow-up characterization. A likelihood-based analysis would need to marginalize over the unknown radius and mass of every host star, which is intractable at this scale. In our framework, stellar parameters can be drawn from a Galactic population model inside the simulator, alongside crowding and completeness, so the network learns the posterior directly. Because inference is amortized, the result can be repeated cheaply across multiple population models, propagating that uncertainty rather than fixing it.

For SBI, the expensive steps---simulation and training---are tied to a survey's selection function and completeness model, are paid once per survey. Inference is then effectively free. A single trained network supports arbitrary subsample comparisons (age, temperature, metallicity), Monte Carlo propagation of stellar parameter uncertainties, and reanalysis as stellar catalogs improve.

\section{Summary \& Conclusion}\label{sec:conclusion}
We have developed and validated a simulation-based inference framework for the planet radius distribution, designed for the age-demographic studies that upcoming surveys will enable. The framework couples a forward simulator (incorporating a bimodal log-normal radius distribution, per-star detection completeness, and radius measurement noise) to an amortized neural posterior estimator built on \texttt{bayesflow}. A single training run produces a network that returns posteriors for any stellar subsample in milliseconds, making it practical to marginalize over stellar age uncertainties by repeating the inference across thousands of Monte Carlo catalog realizations.

We find that:

\begin{enumerate}[noitemsep]
	\item Inference quality is planet-count limited. Simple models (e.g., 2 parameter mixture weight and total occurrence) are informative with $\sim$40 planets.
    \item Location parameters (3- and 4-parameter models) require $\sim$200 detected planets.
    \item Full description of the radius distribution requires $\sim$1{,}800 detected planets, approximately the full Kepler sample.
	\item The current young star population cannot resolve predicted age evolution. To measure a population difference of $\Delta w_0\approx0.13$ requires $\sim$190 detected young planets.
    \item A population difference of $\Delta\mu_{\textrm{SN}}\gtrsim$0.2\,R$_{\oplus}$ requires $\sim$2{,}000 detected young planets with the current Kepler old sample size.
	\item With sufficient sample sizes, stars do not need to be precisely characterized. For a currently-measurable $\Delta\mu_{\textrm{SN}}=$0.6\,R$_{\oplus}$, stellar samples can be 50\% contaminated if the planet sample size increases to $\sim$270 detected planets.
\end{enumerate}

Because inference is planet-count limited, we calculate planet sample sizes required to detect population differences. These numbers are model dependent but survey agnostic; i.e., a similar model trained on TESS data requires the same number of young planets to measure any population differences.

The trained models, simulation code, and inference pipeline are available at this Github link: \url{https://github.com/aedattilo/kepler-age}. The framework transfers to any survey for which a per-star completeness model can be simulated.

\begin{acknowledgments}
This research was supported by Rising Researcher award ICDS\_RR25\_027474 from Penn State’s Institute for Computational and Data Sciences (ICDS); computational infrastructure was provided by the Penn State ICDS Roar Core Facility (RRID:SCR\_026424).
This work was partially supported by funding from the Center for Exoplanets and Habitable Worlds. The Center for Exoplanets and Habitable Worlds is supported by the Pennsylvania State University and the Eberly College of Science.

Claude Code (Opus 5.5, Sonnet 4.6) was used in the preparation of this manuscript for code optimization and manuscript proofreading.
\end{acknowledgments}

%
\facilities{Kepler, Gaia}

\software{astropy \citep{astropy}, pandas \citep{pandas}, emcee \citep{emcee}, scipy \citep{scipy}, bayesflow \citep{kuhmichel2026}}



\appendix

\section{Validation of the 2-, 3-, 5-, and 6-parameter models}\label{app:val}
Section~\ref{sec:model val} validates the 4-parameter model, the main-text exemplar, against three diagnostics: parameter recovery, simulation-based calibration, and comparison with MCMC. Here we show that the remaining rungs of the ladder, the 2-, 3-, 5-, and 6-parameter variants, pass the same three diagnostics.

Table~\ref{tab:recovery} reports the statistics for all recovery plots; Table~\ref{tab:sbc} reports the empirical SBC coverage. We include a figure set for all diagnostic plots at $N_\star=85{,}000$.

\begin{deluxetable*}{lcccccc}
\tablecaption{Parameter recovery and empirical posterior coverage for the 2-, 3-, 4-, 5-, and 6-parameter models, each evaluated on 500 simulated datasets drawn from the full training prior. R is the Pearson correlation between the posterior median and the true value; NRMSE is the root mean square error normalized by the standard deviation of the true values. The coverage columns give the fraction of datasets whose true value falls within the central credible interval at each nominal level. \label{tab:recovery}\label{tab:sbc}}
\tablehead{
\colhead{Parameter} & \colhead{R} & \colhead{NRMSE} & \colhead{50\%} & \colhead{68\%} & \colhead{90\%} & \colhead{95\%}
}
\startdata
\cutinhead{2-parameter, $N_\star = 2{,}000$}
$w_0$                 & 0.951 & 0.310 & 0.48 & 0.70 & 0.93 & 0.97 \\
$\eta$                & 0.838 & 0.553 & 0.49 & 0.70 & 0.91 & 0.96 \\
\cutinhead{2-parameter, $N_\star = 85{,}000$}
$w_0$                 & 0.999 & 0.053 & 0.53 & 0.68 & 0.90 & 0.95 \\
$\eta$                & 0.996 & 0.093 & 0.51 & 0.69 & 0.93 & 0.98 \\
\cutinhead{3-parameter, $N_\star = 85{,}000$}
$w_0$                 & 0.997 & 0.071 & 0.53 & 0.71 & 0.94 & 0.98 \\
$\mu_\mathrm{SN}$     & 0.997 & 0.078 & 0.53 & 0.75 & 0.93 & 0.96 \\
$\eta$                & 0.996 & 0.094 & 0.53 & 0.69 & 0.92 & 0.96 \\
\cutinhead{4-parameter, $N_\star = 85{,}000$}
$w_0$                 & 0.986 & 0.169 & 0.47 & 0.67 & 0.93 & 0.97 \\
$\mu_\mathrm{SE}$     & 0.985 & 0.173 & 0.50 & 0.66 & 0.91 & 0.95 \\
$\mu_\mathrm{SN}$     & 0.993 & 0.118 & 0.49 & 0.67 & 0.91 & 0.95 \\
$\eta$                & 0.958 & 0.289 & 0.49 & 0.65 & 0.90 & 0.94 \\
\cutinhead{5-parameter, $N_\star = 85{,}000$}
$w_0$                 & 0.983 & 0.182 & 0.49 & 0.68 & 0.92 & 0.95 \\
$\mu_\mathrm{SE}$     & 0.978 & 0.209 & 0.50 & 0.67 & 0.90 & 0.96 \\
$\mu_\mathrm{SN}$     & 0.991 & 0.131 & 0.51 & 0.70 & 0.90 & 0.95 \\
$\sigma_\mathrm{SN}$  & 0.982 & 0.189 & 0.48 & 0.68 & 0.89 & 0.94 \\
$\eta$                & 0.967 & 0.258 & 0.50 & 0.69 & 0.92 & 0.96 \\
\cutinhead{6-parameter, $N_\star = 85{,}000$}
$w_0$                 & 0.949 & 0.319 & 0.53 & 0.72 & 0.92 & 0.97 \\
$\mu_\mathrm{SE}$     & 0.895 & 0.454 & 0.51 & 0.70 & 0.91 & 0.95 \\
$\mu_\mathrm{SN}$     & 0.980 & 0.201 & 0.53 & 0.70 & 0.91 & 0.95 \\
$\sigma_\mathrm{SE}$  & 0.915 & 0.410 & 0.52 & 0.69 & 0.90 & 0.95 \\
$\sigma_\mathrm{SN}$  & 0.965 & 0.264 & 0.53 & 0.70 & 0.93 & 0.97 \\
$\eta$                & 0.965 & 0.263 & 0.50 & 0.68 & 0.91 & 0.96 \\
\enddata
\tablecomments{Test parameters are drawn from the full prior rather than a restricted core region, so these statistics include points at the prior boundaries, where truncation inflates the scatter. 
}
\end{deluxetable*}

\begin{figure*}
    \centering
    \includegraphics[width=\textwidth]{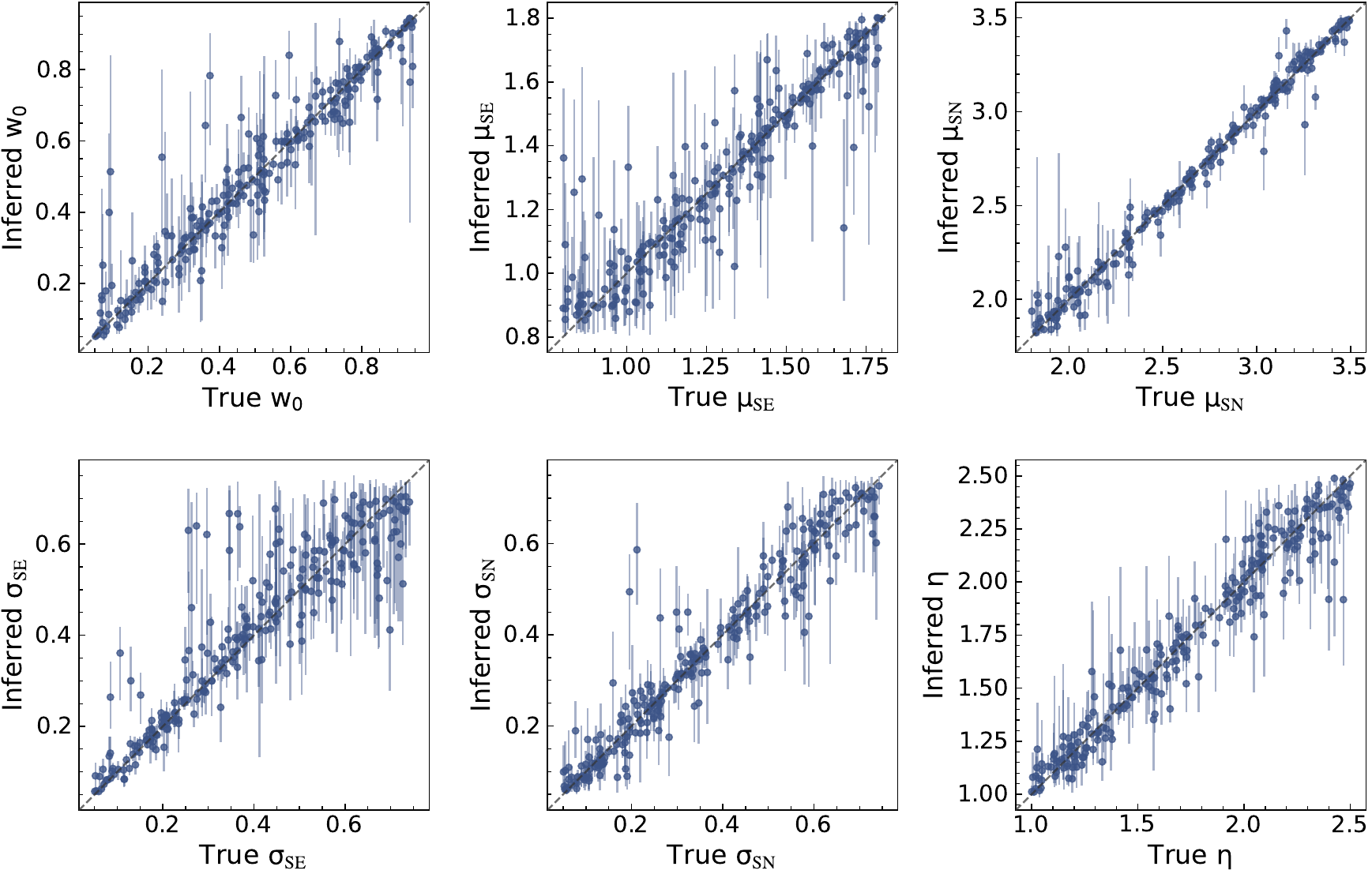}
    \caption{Parameter recovery at $N_\star = 85{,}000$ for the 6-parameter model. The complete figure set (12 images), covering the 2-, 3-, 5-, and 6-parameter models for all three types of validation plots, is available in the ancillary files accompanying this preprint.}
    \label{fig:valset}
\end{figure*}

\bibliography{sample7}{}
\bibliographystyle{aasjournalv7}



\end{document}